\documentclass[%
 reprint,
 pra,
 floatfix,
 amsmath,amssymb,
 aps, twocolumn
]{revtex4}
\usepackage{graphicx}
\usepackage{appendix}
\usepackage{xcolor}
\usepackage{hyperref}
\usepackage[capitalise]{cleveref}
\usepackage{xspace}
\usepackage{upgreek}
\usepackage{orcidlink}

\begin{document}
\title{Grazing-incidence parametric x-ray radiation from a continuous-wave electron beam: \\Absorption- and evanescence-limited regimes}
\author{Jyotirmoy De \orcidlink{0009-0002-7313-4440} and Ze-an Peng~\orcidlink{0009-0009-8922-9832}}
\email{zean.peng@mpi-hd.mpg.de}
\affiliation{Max-Planck-Institut f\"ur Kernphysik, Saupfercheckweg 1, 69117 Heidelberg, Germany}
\date{\today}
 
\begin{abstract}
{Parametric x-ray radiation (PXR), generated when relativistic charged particles traverse a crystal, offers a tunable x-ray source complementary to synchrotron and undulator radiation. We study PXR generated by a continuous-wave (CW) electron beam, referred to as CW-PXR, in the grazing-incidence geometry, where the electrons move parallel to and close to a crystal surface. We cover the full range of accessible cutting angles of the lattice planes up to grazing diffraction (GD), including the extremely asymmetric diffraction (EAD) geometry. Using x-ray dynamical diffraction theory and averaging over the CW-beam phase space, we identify two regimes of PXR generation, absorption limited and evanescence limited, distinguished by whether the radiation exits the crystal above or below the critical angle of total external reflection. Since the PXR emission direction is fixed by the lattice, the critical cutting angle separating the two regimes is set by the crystal and the Bragg reflection and, away from absorption edges, is independent of the photon energy. In the absorption-limited regime, CW-PXR is generated within tens of micrometers below the surface, and for the same angular acceptance, photon rates comparable to or even higher than that of the EAD geometry are achieved over broad ranges of cutting angles and photon energies. In the evanescence-limited regime, it originates only from a nanometer-thin surface layer, and the photon rate drops by orders of magnitude. The photon rate is highest at the lowest accessible cutting angle and for a beam centered a few micrometers inside the crystal, whereas the GD peak of the single-electron PXR is averaged out. These features result from the comparison between the generation depth and the characteristic length scales of the CW electron beam, which differ qualitatively from those of microbunched XFEL electron beams. Near an absorption edge of the crystal, the two regimes leave distinctly different imprints on the Bragg-energy dependence of the photon rate, a broadband suppression above the edge and a localized dip, respectively, which allow the generation regime to be identified experimentally and are relevant to absorption-edge-based applications such as K-edge subtraction imaging.}
\end{abstract}

\maketitle

\section{Introduction}\label{sec1}
Compact and tunable x-ray sources are of considerable interest for applications in x-ray spectroscopy and materials characterization~\cite{Compactxraysource}. The brightest x-ray sources, such as x-ray free-electron lasers (XFELs)~\cite{XFEL1, XFEL2, XFEL3, XFEL4, XFEL5} and synchrotrons~\cite{synchrotron1, synchrotron2, synchrotron3}, rely on large-scale and costly facilities. Parametric x-ray radiation (PXR) offers a complementary approach to x-ray generation using moderate-scale electron accelerators. PXR is generated when the virtual-photon fields associated with relativistic charged particles are diffracted by the atomic planes of a crystal, producing quasi-monochromatic x-rays whose photon energy can be tuned through the crystal orientation and the observation direction~\cite{PXRtextbook,PXR1983,PXR1986, PXR1972,PXR19722}. It belongs to a broader class of radiation processes in which the electromagnetic field of a uniformly moving charge is converted into radiation by a periodic medium, which also includes resonance transition radiation~\cite{General-radiation-from-electrons,Resonance-transition-radiation} and Smith-Purcell radiation~\cite{General-radiation-from-electrons,Smith-Purcell-radiation}. PXR has been demonstrated as a source for x-ray imaging~\cite{PXRimaging1, PXRimaging2, PXRimaging3} and as a probe of electron-beam parameters~\cite{PXR-beam-diagnostics1, PXR-beam-diagnostics2}, and it has been proposed for medical applications~\cite{PXR-medical}. More recently, tunable PXR has also been observed from van der Waals crystals driven by electrons of tabletop energies, both in thin films~\cite{PXR-vanderWaals1} and in bulk crystals~\cite{PXR-vanderWaals2}.

The main limitation of PXR is its relatively low photon yield, and two complementary routes have been pursued to enhance it. The first is to engineer the diffraction geometry, for example the Bragg geometry~\cite{Bragg-geometry}, the Laue geometry~\cite{Laue-geometry}, and the extremely asymmetric diffraction (EAD) geometry~\cite{PXRtextbook, EAD1}. The EAD geometry, studied in recent years, has been identified as particularly favorable for PXR generation and has been proposed as the basis of a parametric M\"ossbauer radiation (PMR) source~\cite{PMR}. In this geometry, the electrons propagate parallel to the crystal surface at grazing incidence, while the PXR is emitted and propagates perpendicular to the crystal surface. The interaction length is thus greatly increased, while the absorption along the exit path is minimized, so that the PXR intensity can be enhanced by orders of magnitude compared with conventional experimental geometries~\cite{EAD1}. Related grazing-incidence geometries have been analyzed for crystals and superlattices~\cite{Grazing-incidence-PXR,PXR-superlattice}, as well as in the context of Smith-Purcell radiation for non-destructive electron-beam diagnostics~\cite{EAD2}. Such geometries require the dynamical theory of x-ray diffraction including specular reflection at the crystal surface, i.e., the four-wave boundary problem~\cite{four-beam-problem-1, four-beam-problem-2, four-beam-problem-3}. As a result, PXR generation is highly sensitive to whether the radiation generated inside the crystal can couple effectively through the crystal surface into vacuum. 

The second route is coherent enhancement: for electron beams that are microbunched at the x-ray wavelength, the virtual-photon fields of different electrons add coherently, giving rise to superradiant enhancement of both PXR and PMR~\cite{SPXR, SPXR2, SPMR}. Such \aa ngstr\"om-scale microbunching, however, has so far been produced only by the high-gain free-electron-laser process and is therefore available at only a handful of XFEL facilities~\cite{XFELsuperradiance}. For the far more widely available electron beams without coherent microbunching~\cite{PXRimaging1,microtron,CEBAF,ELBE}, including continuous-wave (CW) electron beams with high average electric currents~\cite{MAMI}, the virtual-photon fields of different electrons add incoherently, and the PXR yield can be enhanced mainly through the diffraction geometry.

A comprehensive analysis of grazing-incidence PXR over the full range of diffraction geometries was presented for microbunched XFEL electron beams in Ref.~\cite{SPMRPRA}. In that study, the emission is coherent, and the photon yield is highest when most electrons travel above the crystal surface, where their virtual-photon field extends far into the vacuum owing to the high electron energy. This result cannot be directly transferred to CW electron beams. Not only is their emission incoherent, but, more importantly, owing to their lower electron energies, the field of electrons traveling in vacuum decays over a much shorter distance from the surface, so that electrons traversing the crystal may contribute substantially to the PXR yield. Therefore, a systematic treatment of PXR generated by CW electron beams, referred to as CW-PXR in the following, is needed that includes electrons traveling in the crystal interior, near the crystal surface, and in vacuum, as well as the multiple scattering of electrons traversing the crystal. In addition, previous treatments have generally assumed that the weakly absorbed Bloch mode dominates the emission, neglecting interference between different Bloch modes~\cite{EAD1,SPXR, PMR}. This approximation is justified for electrons deep inside the crystal, but not necessarily for electrons close to the crystal surface, where both modes may contribute. 

How these effects together shape the CW-PXR yield across the full range of grazing-incidence geometries has not been examined systematically. This question is of practical as well as fundamental interest. On the one hand, the EAD geometry exists only at a single photon energy for a given lattice reflection, so that its high yield comes at the expense of the tunability that is the main advantage of PXR. It is also unclear whether comparable yields can be obtained away from it for CW-PXR. On the other hand, as the lattice planes approach the grazing-diffraction orientation, PXR generated inside the crystal can no longer leave the crystal freely, and its escape becomes governed by total external reflection. In the reciprocal picture, this problem maps onto grazing-incidence x-ray diffraction, which has been studied extensively for external x-ray beams~\cite{four-beam-problem-1, four-beam-problem-2, four-beam-problem-3}, where the grazing angle can be chosen freely. For PXR, in contrast, the grazing angle is fixed by the lattice through the cutting angle, and the radiation originates from the field of electrons distributed inside the crystal, near its surface, and in vacuum. The consequences of these constraints for CW-PXR generation so far remain unexplored.

In this paper, we address these questions by developing a theoretical framework for CW-PXR in the grazing-incidence geometry, which combines the two-wave dynamical diffraction theory~\cite{Two-wave-dynamical-diffraction} with four-wave boundary conditions~\cite{four-beam-problem-1, four-beam-problem-2, four-beam-problem-3} and an average over the CW-beam phase space, including the interference between Bloch modes and the multiple scattering of electrons. We apply it to a 1-GeV CW electron beam typical of the Mainz Microtron (MAMI) facility~\cite{MAMI} and to the silicon (400) and iron (110) reflections, the latter with the Fe K-absorption edge in its tuning range. We show that PXR generation falls into two regimes, absorption limited and evanescence limited, separated by a critical cutting angle that, away from absorption edges, is independent of the photon energy. For CW electron beams, in contrast to microbunched XFEL electron beams, the photon rate is highest at the lowest accessible cutting angle rather than near the critical cutting angle, and for a beam centered a few micrometers inside the crystal. Near-surface features of the single-electron emission are averaged out, so that the single-Bloch-mode treatment, previously applied to the EAD geometry, remains valid over the full range of cutting angles. These results can be understood from the comparison between the generation depth in the two regimes and the transverse excursion of the electrons along the crystal, which also determines the optimum geometry. In the absorption-limited regime, photon rates comparable to that of the EAD geometry are retained over broad ranges of cutting angles and photon energies. Near an absorption edge, the two regimes leave distinctly different signatures that allow them to be identified experimentally.

The paper is organized as follows. In Sec.~\ref{sec2}, we present the theoretical framework for PXR generated by a single electron and by a CW electron beam in the grazing-incidence geometry, and introduce the absorption-limited and evanescence-limited regimes. In Sec.~\ref{sec3}, we analyze the dependence of the CW-PXR photon rate on the electron-beam position and the cutting angle across the two regimes. In Sec.~\ref{sec4}, we turn to the photon-energy dependence, discussing photon-energy tuning away from the EAD geometry and its Bragg energy, as well as the signatures of an absorption edge in the two regimes. Section~\ref{sec5} gives the conclusion and outlook. The general expressions for the CW-PXR photon rate are given in the Appendix.

\section{Theoretical framework}\label{sec2}

\subsection{Diffraction geometry}\label{subsec2A}
\begin{figure}[t]
\centering
\includegraphics[width=8.1cm,keepaspectratio,clip]{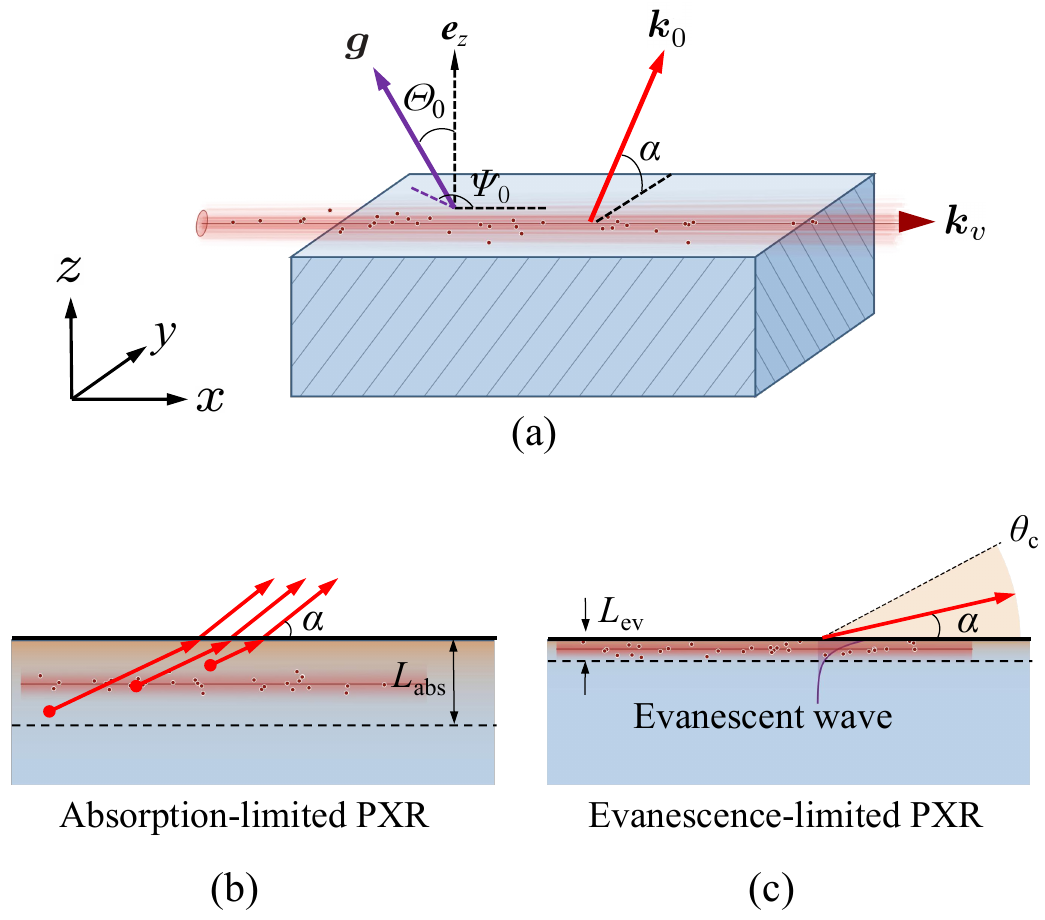}
\caption{(a) Grazing-incidence geometry of CW-PXR. The crystal occupies the half-space $z<0$, with its surface in the $x$-$y$ plane. The CW electron beam moves along the $x$ axis, parallel to the surface, at $z=a_0$, with $a_0>0$ in vacuum and $a_0<0$ inside the crystal. The reciprocal lattice vector $\boldsymbol{g}$ is specified by the cutting angle $\varTheta_0$ relative to the surface normal and by the azimuth $\varPsi_0$ relative to the electron velocity $\boldsymbol{v}$. The PXR with wave vector $\boldsymbol{k}_0=\omega_{\textrm{B}}\boldsymbol{n}_0/c$ exits at the angle $\alpha$ relative to the crystal surface, with $\sin\alpha=g\cos\varTheta_0/k_0$. (b) Absorption-limited regime, $\alpha>\theta_{\textrm{c}}$, where $\theta_{\textrm{c}}$ is the critical angle of total external reflection: PXR generated within the absorption depth $L_{\textrm{abs}}$ below the surface propagates through the crystal into vacuum, so that the generation depth is set by the absorptive part of the susceptibility. (c) Evanescence-limited regime, $\alpha<\theta_{\textrm{c}}$: PXR propagating in the crystal is refracted into exit angles $\alpha\geqslant\theta_{\textrm{c}}$, so that PXR emitted into the shaded angular range $0<\alpha<\theta_{\textrm{c}}$ originates only from the evanescent field within the evanescence depth $L_{\textrm{ev}}=1/(k_0\sqrt{\theta_{\textrm{c}}^2-\alpha^2})$ below the surface, which is set by refraction rather than absorption. In the reciprocal picture used in the calculations, this regime corresponds to total external reflection of the incident plane wave.}
\label{Figure1}
\end{figure}

We start by considering an idealized diffraction geometry in which the angular spreads of both the electron beam and the emitted PXR photons are neglected. As sketched in Fig.~\ref{Figure1}(a), the crystal occupies the half-space $z<0$, with its surface lying in the $x$-$y$ plane at $z=0$. In the grazing-incidence configuration, the electrons travel parallel to the crystal surface at $z=a_0$ with a mean velocity $\boldsymbol{v}=v\boldsymbol{e}_x$~\cite{EAD1, EAD2}, where $a_0>0$ and $a_0<0$ correspond to the electrons traveling in vacuum and inside the crystal, respectively. The emitted PXR is characterized by a wave vector $\boldsymbol{k}_0$ and a Bragg frequency $\omega_{\textrm{B}}=c{k}_0$. To facilitate the theoretical analysis, we adopt a reciprocal scattering geometry in which the radiation-detection problem is mapped onto a source-free x-ray diffraction problem~\cite{reciprocity-theorem}. Specifically, the detected wave is treated as an incident plane wave from the vacuum by reversing its propagation direction, such that the incident wave vector is defined as $\boldsymbol{k}=-\boldsymbol{k}_0=-k_0\boldsymbol{n}_0=k_0(\sin\theta_0\cos\phi_0,~\sin\theta_0\sin\phi_0,~\cos\theta_0)$.

In the classical electrodynamical description of PXR in terms of virtual photons, the radiation arises from the diffraction of the virtual-photon field associated with the moving electrons by the periodic crystal lattice. In the direct picture of PXR, the virtual-photon wave vector is given by $\boldsymbol{k}_v=\omega_{\textrm{B}}\boldsymbol{v}/v^2$, while the emitted photon has the wave vector $\boldsymbol{k}_0=\omega_{\textrm{B}}\boldsymbol{n}_0/c$. These wave vectors are related by the Bragg diffraction condition
\begin{align}
\frac{\omega_{\textrm{B}}}{v^2}\boldsymbol{v}+{\boldsymbol{g}}=\frac{\omega_{\textrm{B}}}{c}\boldsymbol{n}_0,
\label{e1}
\end{align}
where $\boldsymbol{g}=g(\textrm{sin}\varTheta_0\textrm{cos}\varPsi_0, \textrm{sin}\varTheta_0\textrm{sin}\varPsi_0, \textrm{cos}\varTheta_0)$ is the reciprocal lattice vector. In the reciprocal picture, the PXR generation process is treated as an x-ray dynamical diffraction problem. The Bragg diffraction condition and the Cherenkov-type phase-matching condition are expressed, respectively, as
\begin{align}
&~~~\boldsymbol{k}+\boldsymbol{g}=\boldsymbol{k}_{\boldsymbol{g}}, \nonumber\\
&1+\frac{1}{\omega_{\textrm{B}}}(\boldsymbol{k_g}\cdot\boldsymbol{v})=0. 
\label{e2}
\end{align}
Here $\boldsymbol{k}$ and $\boldsymbol{k}_{\boldsymbol{g}}$ denote the wave vectors of the forward and diffracted waves, respectively, in the reciprocal picture. The EAD-PXR geometry discussed in Refs.~\cite{EAD1, EAD2, SPXR} is restricted to a particular configuration in which the PXR wave vector is normal to the crystal surface, whereas the electrons propagate parallel to the surface. This configuration corresponds to $(\varTheta_0, \theta_0)=(45^{\circ}, 180^{\circ})$. In contrast, our approach accommodates a more general diffraction geometry for CW-PXR, of which the EAD configuration is a special case. In this more general geometry, the orientation of the reciprocal lattice vector $\boldsymbol{g}$ can be varied by changing $\varTheta_0$. In particular, the geometry remains tunable through $\varTheta_0$ even for the Bragg angle $\theta_{\textrm{B}}=45^{\circ}$ discussed in Refs.~\cite{EAD1, EAD2, SPXR}, while the PXR emission direction is determined by $\textrm{cos}\theta_0=-{g}\textrm{cos}\varTheta_0/k_0$.

We now include angular deviations from the nominal directions. Since the virtual-photon field of an electron has an angular spread of order $\sqrt{\gamma^{-2}+|\chi'_0|}$ ($\chi'_0$ is the real part of the crystal susceptibility $\chi_0$)~\cite{PXRtextbook}, with $\gamma$ denoting the Lorentz factor, PXR is emitted within a cone around its nominal direction, and an angular deviation of the electron velocity shifts this cone. We thus describe these angular deviations by parameterizing the electron velocity and the incident wave vector as 
\begin{align}
\boldsymbol{v}=&v(\textrm{cos}\theta_{\textrm{e}}\boldsymbol{e}_x
+\boldsymbol{\theta}_{\textrm{e}}),~~~\boldsymbol{k}=k_0(-\textrm{cos}\theta\boldsymbol{n}_0
+\boldsymbol{\theta}),\nonumber\\
\boldsymbol{\theta}_{\textrm{e}}=&\theta_{\textrm{e}y}\boldsymbol{e}_y+\theta_{\textrm{e}z}\boldsymbol{e}_z,~~~~~~\boldsymbol{\theta}=\theta_x\boldsymbol{e}'_x+\theta_y\boldsymbol{e}'_y.
\label{e3}
\end{align}
Here, $\boldsymbol{e}'_x=\boldsymbol{e}_{\pi}$ and $\boldsymbol{e}'_y=\boldsymbol{e}_{\sigma}$ are the unit polarization vectors parallel and perpendicular, respectively, to the diffraction plane spanned by $\boldsymbol{k}$ and $\boldsymbol{g}$. Both angular deviations are assumed to be small, i.e., $|\boldsymbol{\theta}_{\textrm{e}}|\ll1$ and $|\boldsymbol{\theta}|\ll1$.

\subsection{Two-wave dynamical diffraction approach}\label{subsec2B}
Within the crystal, the electromagnetic fields are described using the two-wave approximation and consist of the forward-propagating waves $\boldsymbol{E}_{\mu s}$ and their Bragg-diffracted counterparts $\boldsymbol{E}_{\boldsymbol{g}\mu s}$, where $\mu=1,2$ labels the Bloch eigenmodes and $s=\sigma,\pi$ the polarization. The corresponding wave vectors are given by $\boldsymbol{k}_{\mu s}=\boldsymbol{k}-k\varepsilon_{\mu s}\boldsymbol{e}_z$ and $\boldsymbol{k}_{\boldsymbol{g}\mu s}=\boldsymbol{k}_{\mu s}+{\boldsymbol{g}}$, respectively, where $\boldsymbol{e}_z$ is the unit normal vector of the crystal surface and $\varepsilon_{\mu s}$ denotes the normal wave vector correction of the $\mu$-th Bloch eigenmode. The Helmholtz equations for the crystal field then reduce to the following two-wave coupled equations~\cite{PXRtextbook, Two-wave-dynamical-diffraction}:
\begin{align}
\Bigg(\frac{k_{\mu s}^{2}}{k^{2}}-1-\chi_{0}\Bigg) E_{\mu s}-c_{s}\chi_{-g}E_{g\mu s}&=0,\nonumber\\
\Bigg(\frac{k_{g\mu s}^{2}}{k^{2}}-1-\chi_{0}\Bigg) E_{g\mu s}-c_{s}\chi_{g}E_{\mu s}&=0, 
\label{e4}
\end{align}
which determine the two Bloch eigenmodes, with the physical solutions selected by the conditions $\textrm{Im}[\varepsilon_{1s}]>0$ and $\textrm{Im}[\varepsilon_{2s}]>0$ for decay into the crystal. Here $c_{\sigma}=1$ and $c_{\pi}=\cos(2\theta_{\textrm{B}})$ are the polarization coefficients. The quantities $\chi_0$ and $\chi_{\pm g}$ represent the Fourier components of the electric susceptibility of the crystal. In the general grazing-incidence geometry, the resulting dispersion equation is of fourth order in $\varepsilon_{\mu s}$. Of its four roots, the two satisfying $\textrm{Im}[\varepsilon_{\mu s}]>0$, which decay into the crystal, define the two Bloch eigenmodes.

At the crystal-vacuum interface, the electromagnetic fields are subject to four-wave boundary conditions~\cite{four-beam-problem-1, four-beam-problem-2, four-beam-problem-3, Grazing-incidence-PXR}. These conditions couple the forward-propagating waves $\boldsymbol{E}_{\mu s}$ and the Bragg-diffracted waves $\boldsymbol{E}_{\boldsymbol{g}\mu s}$ inside the crystal to the Fresnel-reflected wave $\boldsymbol{E}^{(\textrm{sp})}_{0s}$ and the specularly diffracted wave $\boldsymbol{E}^{\textrm{(sp)}}_{\boldsymbol{g}s}$ in the vacuum region. The resulting boundary equations read~\cite{Grazing-incidence-PXR, four-beam-problem-1, four-beam-problem-2, four-beam-problem-3}
\begin{align}
1+E_{0s}^{(\mathrm{sp})}&=E_{1s}+E_{2s},\nonumber\\
E_{gs}^{(\mathrm{sp})}&=E_{g1s}+E_{g2s},\nonumber\\
\nu_0+\nu_0^{(\mathrm{sp})}E_{0s}^{(\mathrm{sp})}
&=(\nu_0-\varepsilon_{1s})E_{1s}+(\nu_0-\varepsilon_{2s})E_{2s},\nonumber\\
\nu_g^{(\mathrm{sp})}E_{gs}^{(\mathrm{sp})}
&=(\nu_g-\varepsilon_{1s})E_{g1s}+(\nu_g-\varepsilon_{2s})E_{g2s}.
\label{e5}
\end{align}
Here, the dimensionless parameters $\nu_0=\boldsymbol{k}\cdot\boldsymbol{e}_z/k_0$ and $\nu_g=\boldsymbol{k}_{\boldsymbol{g}}\cdot\boldsymbol{e}_z/k_0=(\boldsymbol{k}+{\boldsymbol{g}})\cdot\boldsymbol{e}_z/k_0$ describe the normal components of the wave vectors of the incident and the kinematically diffracted waves, respectively. Similarly, $\nu^{(\textrm{sp})}_0=\boldsymbol{k}^{(\textrm{sp})}\cdot\boldsymbol{e}_z/k_0$ and $\nu^{(\textrm{sp})}_g=\boldsymbol{k}^{(\textrm{sp})}_{\boldsymbol{g}}\cdot\boldsymbol{e}_z/k_0$ characterize the normal propagation components of the Fresnel-reflected wave and the specularly diffracted wave in vacuum, respectively. Their tangential components equal those of $\boldsymbol{k}$ and $\boldsymbol{k}+\boldsymbol{g}$, respectively, and their normal components follow from $\boldsymbol{k}^{(\textrm{sp})}\cdot\boldsymbol{k}^{(\textrm{sp})}=\boldsymbol{k}^{(\textrm{sp})}_{\boldsymbol{g}}\cdot\boldsymbol{k}^{(\textrm{sp})}_{\boldsymbol{g}}=k_0^2$. Since the tangential component of $\boldsymbol{k}_{\boldsymbol{g}}$ exceeds $k_0$, $\nu^{(\textrm{sp})}_g$ is imaginary, and the specularly diffracted wave is evanescent in vacuum.

\subsection{PXR photon rate}\label{subsec2C}
The PXR amplitude is determined by the time integral of the Bragg-diffracted wave projected onto the electron velocity along its trajectory. In the present geometry, the Cherenkov-type phase-matching condition is satisfied for the diffracted wave $\boldsymbol{E}_{\boldsymbol{g}s}$, which comprises the contributions from both $\boldsymbol{E}_{\boldsymbol{g}\mu s}$ inside the crystal and $\boldsymbol{E}^{(\textrm{sp})}_{\boldsymbol{g}s}$ in vacuum. Consequently, the contribution of the diffracted wave to the PXR amplitude accumulates coherently along the electron trajectory, whereas that of the forward wave is suppressed by phase mismatch over the interaction length $L$. For a single electron, the number of photons emitted per unit frequency interval and per unit solid angle around frequency $\omega$ and the direction $\boldsymbol{k}_0=-\boldsymbol{k}$ is given by~\cite{PXRtextbook}
\begin{align}
\frac{\partial^2 N_s}{\partial \omega \partial \Omega}=
\frac{e^2 \omega}{16\pi^3\hbar\varepsilon_0 c^3}\left | \int_0^{\frac{L}{v}}\boldsymbol{E}_{\boldsymbol{g}s}\big(\boldsymbol{r}(t), \omega\big)\cdot\boldsymbol{v}\: e^{i\omega t}\textrm{d}t\right|^2.
\label{e6}
\end{align}
Here, the electron trajectory is $\boldsymbol{r}(t)=\boldsymbol{r}_0+\boldsymbol{v}t$, where $\boldsymbol{r}_0$ denotes the initial position of the electron. The integration limits correspond to the grazing-incidence geometry considered here, in which the electron travels along the crystal surface over a distance $L$.

Upon integrating over frequency, the angular distribution of the single-electron PXR photon yield associated with a single diffracted mode, either $E_{\boldsymbol{g}s}=\boldsymbol{E}_{\boldsymbol{g}\mu s}$ or $\boldsymbol{E}^{(\textrm{sp})}_{\boldsymbol{g}s}$, is given by~\cite{EAD1, EAD2, PMR, SPXR}
\begin{align}
\frac{\partial^2 N_{s}}{\partial \theta_x \partial \theta_y}=&\frac{e^2 }{16\pi^2\hbar \varepsilon_0c}\frac{(\boldsymbol{e}_{\boldsymbol{g}s}\cdot\boldsymbol{e_v})^2}{(1-\textrm{cos}(2\theta_\textrm{B}))}|E_{\boldsymbol{g}s}|^2\nonumber\\&\times\Bigg(\frac{1-e^{-2kL\xi_s|\theta_{\textrm{e}z}|}}{\xi_s|\theta_{\textrm{e}z}|}\Bigg)e^{-2k\xi_s|z_0|}. 
\label{e7}
\end{align}
Here, $\boldsymbol{e}_{\boldsymbol{v}}=\boldsymbol{v}/v$ and $\boldsymbol{e}_{\boldsymbol{g}s}(s=\sigma, \pi)$ are the unit polarization vectors of the diffracted waves, defined as $\boldsymbol{e}_{\boldsymbol{g}\sigma}=({\boldsymbol{k}\times\boldsymbol{g}})/{|\boldsymbol{k}\times \boldsymbol{g}|}$ and $\boldsymbol{e}_{\boldsymbol{g}\pi}=({\boldsymbol{k}_{\boldsymbol{g}}\times \boldsymbol{e}_{\boldsymbol{g}\sigma}})/{|\boldsymbol{k}_{\boldsymbol{g}}\times \boldsymbol{e}_{\boldsymbol{g}\sigma}|}$~\cite{PXRtextbook}. The parameter $z_0$ specifies the position of the electron trajectory relative to the surface, and $\xi_s=\varepsilon_{\mu s}''$ for $z_0<0$ and $\xi_s=\eta$ for $z_0>0$. The quantities $\varepsilon_{\mu s}''=\textrm{Im}[\varepsilon_{\mu s}]$ and $\eta=-i\nu_g^{(\textrm{sp})}=\sqrt{\gamma^{-2}+\theta^2_{gy}}$ characterize the attenuation of the wave $\boldsymbol{E}_{\boldsymbol{g}\mu s}$ inside the crystal and the wave $\boldsymbol{E}_{\boldsymbol{g}s}^{(\textrm{sp})}$ in vacuum, respectively, where $\theta_{gy}$ is the angular deviation of $\boldsymbol{k}_{\boldsymbol{g}}$ along the $\sigma$-polarization direction. Since the diffracted wave vector $\boldsymbol{k}_{\boldsymbol{g}}$ is nearly parallel to the crystal surface, the second Bloch mode is strongly attenuated, with $\varepsilon''_{2s}\sim\sqrt{|\chi_0|}$, whereas the attenuation of the first mode is governed by weak absorption, with $\varepsilon''_{1s}\sim\chi''_0$. Consequently, for electrons not too close to the surface, the diffracted field $\boldsymbol{E}_{\boldsymbol{g}1s}$ dominates the PXR~\cite{EAD1}. In the nominal emission direction ($\theta_{gy}=0$), the attenuation rate is $\eta=\gamma^{-1}$~\cite{EAD2}, reflecting the mismatch between the wavenumbers of the virtual-photon field $k_v=\omega/v$ and the real PXR photons $k=\omega/c$. When the electron is located close to the crystal surface [$|z_0|<(k_0\varepsilon''_{2s})^{-1}$], the interference between the two Bragg diffracted waves of the two eigenmodes, $\boldsymbol{E}_{\boldsymbol{g}1s}$ and $\boldsymbol{E}_{\boldsymbol{g}2s}$, may become relevant. This surface-induced interference was neglected in Refs.~\cite{EAD1, EAD2, SPXR, PMR}. To account for the interference, we expand the squared modulus of the diffracted-field amplitude in Eq.~(\ref{e6}) into the individual-mode contributions and their cross term. The latter is characterized by $E_{\boldsymbol{g}1s} E^{*}_{\boldsymbol{g}2s}\textrm{exp}[{ik_0(\varepsilon'_{1s}-\varepsilon'_{2s})|z_0|}]$, together with an attenuation factor governed by the average of their attenuation coefficients $\xi_s=(\varepsilon''_{1s}+\varepsilon''_{2s})/2$.

We now extend the single-electron calculation to a realistic CW electron beam with a finite emittance. The single-electron PXR signal obtained from Eq.~(\ref{e7}) provides the basis for calculating the CW-beam PXR photon rate and assessing how the electron-beam emittance affects the resulting signal. We assume a Gaussian distribution of the electron transverse positions and angular deviations. The resulting PXR photon distribution is obtained by averaging the single-electron photon distribution over the beam phase space. Accordingly, the PXR photon rate is given by~\cite{EAD1, EAD2, PMR}
\begin{align}
\frac{\partial^2 N^{(\textrm{CW})}_{s}}{\partial \theta_x \partial \theta_y}=N_{\textrm{e}}\iint \textrm{d}^2 \boldsymbol{\theta}_{\textrm{e}}  \int\textrm{d}z_0\rho(\boldsymbol{\theta}_{\textrm{e}})\mathcal{D}(z_0)\bigg( \frac{\partial^2 N_s}{\partial\theta_x \partial\theta_y}\bigg),
\label{e8}
\end{align}
where the distribution functions are given by~\cite{EAD1, EAD2, PMR}
\begin{align}
    \rho(\boldsymbol{\theta}_{\textrm{e}})
=&\frac{1}{\pi\sigma_a^2}
e^{-\big({\theta}_{\textrm{e}y}^2+{\theta}_{\textrm{e}z}^2\big)/\sigma_a^2},\nonumber\\
\mathcal{D}(z_0)
=&\frac{1}{\sqrt{\pi}\sigma_t}
e^{-\left(z_0-a_0\right)^2/\sigma_t^2}.
\label{e9}
\end{align}
Here, $N_{\textrm{e}}=I/e$ is the number of electrons per unit time for an average beam current $I$, and $\sigma_t$ and $\sigma_a$ denote the transverse size and the angular spread of the electron beam, respectively. Because $E_{\boldsymbol{g}s}$ and $\xi_s$ in Eq.~(\ref{e7}) take different forms inside and outside the crystal, the integration over the transverse position of electrons $z_0$ is split at the crystal surface into contributions from the crystal ($z_0\leqslant0$) and the vacuum ($z_0\geqslant0$). Owing to the Cherenkov-type phase-matching condition, the emission frequency is correlated with the angular deviation $\theta_x$ in the diffraction plane, $\omega_{\textrm{B}}\approx\omega(1+\theta_x\cot\theta_{\textrm{B}})$, which reduces to $\omega_{\textrm{B}}\approx\omega(1+\theta_x)$ in the EAD geometry~\cite{EAD1}. Since we are interested in the dependence on the Bragg energy, and especially in absorption-edge signatures, which are much narrower than the energy spread of the photons across the emission cone, we focus on photons at the Bragg frequency $\omega_{\textrm{B}}$, which are emitted along the nominal direction $\theta_x=0$, and calculate their rate $N$ per unit angular acceptance in the diffraction plane, integrated over $\theta_y$. Since $\boldsymbol{e}_{\boldsymbol{g}\pi}\cdot\boldsymbol{e}_{\boldsymbol{v}}=-\theta_x$ vanishes at $\theta_x=0$, only $\sigma$-polarized PXR contributes to $N$.

To account for multiple scattering of electrons in the crystal, we replace the angular spread $\sigma_a$ with an effective angular spread $\tilde{\sigma}_a$ for the contribution from electrons inside the crystal. The effective angular spread is given by $\tilde{\sigma}_a=\sqrt{\sigma_a^2+\theta_s^2}$ with 
$\theta_s^2=\left({E_k}/E_{\textrm{e}}\right)^2({L}/{L_{\mathrm R}})$~\cite{Radiation-length}, where $\theta_s$ characterizes the additional angular broadening, $E_k=21~\textrm{MeV}$ is the characteristic scattering energy, $E_{\textrm{e}}$ is the electron energy, and $L_{\mathrm R}$ is the radiation length of the crystal.

\subsection{Absorption- and evanescence-limited regimes}\label{subsec2D}
For cutting angles well below $90^\circ$, the exit angle $\alpha=\theta_0-\pi/2$ of the PXR relative to the crystal surface is much larger than the critical angle $\theta_{\textrm{c}}=\sqrt{|\chi'_0|}$ of total external reflection, so that the attenuation of the first Bloch mode, which dominates the PXR, is governed by absorption,
\begin{align}
\varepsilon''_{1s}\approx\frac{1}{2\sin\alpha}\,\textrm{Im}\bigg[\chi_0-\frac{c_s^2\chi_g\chi_{-g}}{\alpha_{\textrm{B}}+\chi_0}\bigg]=\frac{\chi''_{\textrm{eff}}}{2\sin\alpha},
\label{e10}
\end{align}
where $\alpha_{\textrm{B}}=({k}^2-k_g^2)/k^2$ is the deviation from the Bragg condition. The corresponding absorption depth is $L_{\textrm{abs}}=(k_0\varepsilon''_{1s})^{-1}$, as depicted in Fig.~\ref{Figure1}(b). As $\varTheta_0$ approaches $90^\circ$, the exit angle $\alpha$ decreases and eventually falls below $\theta_{\textrm{c}}$, so that the PXR generated inside the crystal can couple into vacuum only through the evanescent field near the crystal surface, as depicted in Fig.~\ref{Figure1}(c). The two PXR generation regimes can be distinguished in terms of the normal components of the wave vectors. Since the virtual-photon wave vector $\boldsymbol{k}_v$ is parallel to the surface, Eq.~(\ref{e1}) fixes the normal component of the PXR wave vector in vacuum by the lattice, $k_0\sin\alpha=g\cos\varTheta_0$. Neglecting the dynamical coupling, the corresponding PXR wave inside the crystal has the normal wave-vector component
\begin{align}
k_z=\sqrt{(g\cos\varTheta_0)^2-k_{\textrm{c}}^2+i\chi''_0k_0^2}\approx k_0\sqrt{\alpha^2-\theta_{\textrm{c}}^2+i\chi''_0},
\label{e11}
\end{align}
where the approximation holds for small $\alpha$, and $k_{\textrm{c}}=k_0\theta_{\textrm{c}}=k_0\sqrt{|\chi_0'|}$ is the critical wave number. (i) For $g\cos\varTheta_0>k_{\textrm{c}}$ (i.e., $\alpha>\theta_{\textrm{c}}$), the PXR wave inside the crystal is predominantly propagating, and its attenuation is set by absorption, so that PXR generation is absorption limited. (ii) For $g\cos\varTheta_0<k_{\textrm{c}}$ (i.e., $\alpha<\theta_{\textrm{c}}$), the PXR wave inside the crystal is predominantly evanescent, and its decay rate $\sqrt{k_{\textrm{c}}^2-(g\cos\varTheta_0)^2}$ is set by refraction, so that PXR generation is evanescence limited and confined to a surface layer of the evanescence depth $L_{\textrm{ev}}=1/\sqrt{k_{\textrm{c}}^2-(g\cos\varTheta_0)^2}$. The crossover between the two regimes occurs at the critical cutting angle
\begin{align}
\cos\varTheta_0^*=\frac{k_{\textrm{c}}}{g}=\frac{k_0\sqrt{|\chi'_0(\omega)|}}{g}.
\label{e12}
\end{align}
Since $g\cos\varTheta_0$ is fixed by the lattice, the photon energy enters the criterion~(\ref{e12}) only through $k_{\textrm{c}}$. Away from resonances of the crystal susceptibility, $|\chi'_0|\propto\omega^{-2}$~\cite{PXRtextbook}, so that $k_{\textrm{c}}$ and hence $\varTheta_0^*$ are independent of the photon energy. The generation regime of a given crystal and reflection is therefore set by the cutting angle alone. Moreover, in the evanescence-limited regime, the generation depth $L_{\textrm{ev}}$ is likewise independent of the photon energy, whereas in the absorption-limited regime, $L_{\textrm{abs}}$ varies with the photon energy through $\chi''_{\textrm{eff}}$ and $\sin\alpha$. This distinguishes PXR from grazing-incidence techniques based on external x-ray beams, such as grazing-incidence diffraction, total-reflection fluorescence, and glancing-angle absorption spectroscopy~\cite{grazing-incidence-spectroscopy1, grazing-incidence-spectroscopy2, grazing-incidence-spectroscopy3}, for which the probing depth is set by the angle of incidence relative to the critical angle. Since the critical angle scales with the x-ray wavelength, the angle of incidence has to be readjusted with the photon energy to keep the probing depth fixed. This energy independence no longer holds when PXR is generated near a resonance of $\chi_0$. Two typical examples are PXR generated near atomic absorption edges of the radiator and PMR involving sharp M\"ossbauer nuclear resonances. In this work, we consider atomic absorption edges, near which the anomalous dispersion reduces $|\chi'_0|$ and shifts $\varTheta_0^*$ toward $90^\circ$.

\section{Photon rate of CW-PXR at a fixed photon energy}\label{sec3}
In this section, we consider PXR generated in a silicon crystal with the (400) reflection, with the crystal parameters taken from the x-ray database~\cite{Susceptibility-Database}. The Bragg energy of the Si (400) reflection in the EAD geometry considered in Refs.~\cite{EAD1,EAD2,SPXR,PMR} is $\hbar\omega_\mathrm{B}=6.45~\mathrm{keV}$. We adopt this energy throughout this section and go beyond the EAD geometry by varying the cutting angle from $\varTheta_0=\theta_{\textrm{B}}=45^\circ$, which corresponds to the EAD geometry, up to $90^\circ$. For the Si (400) reflection, Eq.~(\ref{e12}) gives the critical cutting angle $\varTheta_0^*\approx89.81^\circ$, so that this range covers the absorption-limited regime up to the immediate vicinity of grazing diffraction, where PXR generation becomes evanescence limited. In Sec.~\ref{sec4}, we extend the analysis to a broader range of Bragg energies. For the Si (400) reflection at $\hbar\omega_\mathrm{B}=6.45~\mathrm{keV}$, the susceptibilities are $\chi_0=-0.24\times10^{-4}+0.83\times10^{-6}i$ and $\chi_g=-0.12\times10^{-4}+0.71\times10^{-6}i$~\cite{Susceptibility-Database}.

The CW electron-beam parameters are representative of the operating conditions at the MAMI facility~\cite{MAMI}, which were also adopted in the theoretical study of PMR~\cite{PMR}. Specifically, the electron energy is $E_{\mathrm{e}}=1~\mathrm{GeV}$ ($\gamma\approx1957$) and the transverse emittance is $\epsilon=\sigma_t\sigma_a=2\times10^{-9}~\mathrm{m}\,\mathrm{rad}$, for which we choose a focused beam size $\sigma_t=2~\upmu\textrm{m}$ and an angular spread $\sigma_a=1~\textrm{mrad}$. The average beam current $I=100~\upmu\mathrm{A}$ corresponds to $N_{\mathrm{e}}=6.25\times10^{14}~\mathrm{s}^{-1}$. Owing to multiple scattering in the Si crystal of length $L=1~\textrm{cm}$, the effective angular spread of electrons inside the crystal becomes $\tilde{\sigma}_a=6.85~\textrm{mrad}$.
\begin{figure}[b]
\centering
\includegraphics[width=8.6cm,keepaspectratio,clip]{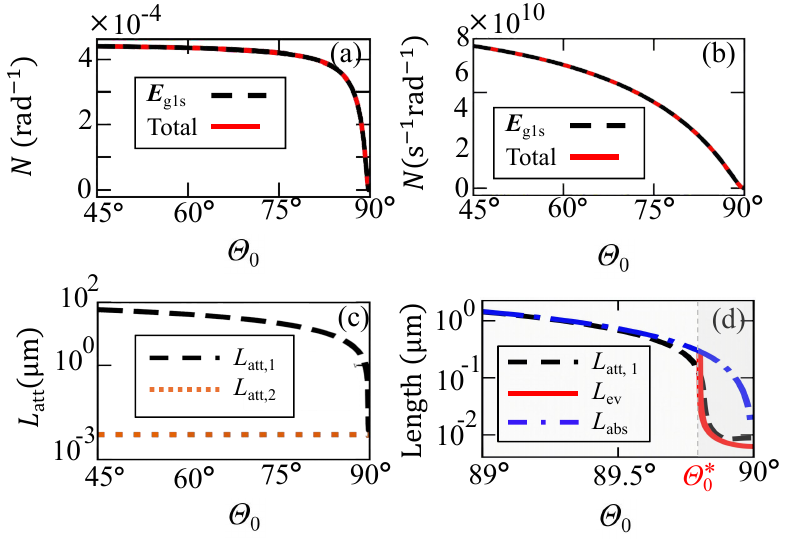}
\caption{(a), (b) Cutting-angle dependence of the PXR photon number for a single electron at $z_0=-1~\upmu\textrm{m}$ (a) and of the photon rate for a CW electron beam centered at $a_0=-1~\upmu\textrm{m}$ (b). The red solid lines show the total photon number and rate, and the black dashed lines show the dominant contribution of $\boldsymbol{E}_{g1s}$ alone. (c) Attenuation lengths $L_{\textrm{att},1}=(k_0\varepsilon''_{1s})^{-1}$ (black dashed line) and $L_{\textrm{att},2}=(k_0\varepsilon''_{2s})^{-1}$ (orange dotted line) of the two Bloch modes as functions of $\varTheta_0$ for $45^{\circ}\leqslant\varTheta_0\leqslant90^{\circ}$, on a logarithmic scale. (d) Close-up of the range $89^{\circ}\leqslant\varTheta_0\leqslant90^{\circ}$, showing $L_{\textrm{att},1}$ (black dashed line), the absorption length $L_{\textrm{abs}}$ (blue dashed-dotted line) from Eq.~(\ref{e10}), and the evanescence length $L_{\textrm{ev}}=1/\sqrt{k_{\textrm{c}}^2-(g\cos\varTheta_0)^2}$ (red solid line), which is defined only for $\varTheta_0>\varTheta_0^*$. The vertical line marks the critical cutting angle $\varTheta_0^*=89.81^{\circ}$, and the shaded region indicates the evanescence-limited regime, where Eq.~(\ref{e10}) does not apply. All results are for the Si (400) reflection at $\hbar\omega_{\textrm{B}}=6.45~\textrm{keV}$. The CW electron-beam parameters are representative of the MAMI facility: $E_{\textrm{e}}=1~\textrm{GeV}$, $\epsilon=2\times10^{-9}~\textrm{m}\,\textrm{rad}$, $\sigma_t=2~\upmu\textrm{m}$, and $\sigma_a=1~\textrm{mrad}$ ($\tilde{\sigma}_a=6.85~\textrm{mrad}$ inside the crystal). For the single electron, the trajectory is inclined by $\theta_{\textrm{e}z}=1~\textrm{mrad}$ relative to the surface.}
\label{Figure2}
\end{figure}

\subsection{Electrons inside the crystal: absorption- and evanescence-limited regimes}\label{subsec3A}
We first compare in Fig.~\ref{Figure2} the PXR photon number for a single electron and the photon rate for a CW electron beam as functions of the diffraction geometry. This comparison shows how the spatial and angular distribution of the CW electron beam modifies the dependence of the photon rate on the geometry. For the typical grazing-incidence configuration, in which the electrons propagate parallel to the crystal surface inside the crystal, Figs.~\ref{Figure2}(a) and~\ref{Figure2}(b) show the results for a single electron at $z_0=-1~\upmu\textrm{m}$ and for a CW electron beam centered at $a_0=-1~\upmu\textrm{m}$, respectively, within the high-photon-rate region discussed in Sec.~\ref{subsec3C}, as functions of the cutting angle over the full range $45^{\circ}\leqslant\varTheta_0\leqslant90^{\circ}$. In both cases, the total is dominated by the contribution of $\boldsymbol{E}_{g1s}$. The reason is seen in Fig.~\ref{Figure2}(c), which compares the attenuation lengths $L_{\textrm{att},\mu}=(k_0\varepsilon''_{\mu s})^{-1}$ of the two Bloch modes. At a depth of $1~\upmu\textrm{m}$, the second Bloch mode, whose attenuation length $L_{\textrm{att},2}$ is only a few nanometers, has decayed, so that the PXR is generated by the first Bloch mode alone. Since most electrons of the CW beam are located at similar depths, much deeper than $L_{\textrm{att},2}$, the single-electron and CW-beam results exhibit a similar dependence on $\varTheta_0$.

Over almost the entire angular range, $\varTheta_0<\varTheta_0^*$, PXR generation is absorption limited. The photon rate is highest in the EAD geometry, $(\varTheta_0,\theta_0)=(45^{\circ},180^{\circ})$, where $N_{\textrm{EAD}}\approx7.44\times10^{10}~\textrm{s}^{-1}\textrm{rad}^{-1}$, and decreases only gradually with increasing $\varTheta_0$. This gradual decrease arises because, at low cutting angles, the attenuation length $L_{\textrm{att},1}$ of several tens of micrometers [see Fig.~\ref{Figure2}(c)] is comparable to the transverse excursion $L\tilde{\sigma}_a\approx70~\upmu$m of the electrons along the crystal, as depicted in Fig.~\ref{Figure3}(a), so that the effective interaction length is limited partly by the crystal length, which is independent of the geometry, and only partly by the $\varTheta_0$-dependent $L_{\textrm{att},1}$. The photon rate therefore decreases much more slowly than $L_{\textrm{att},1}$.

As $\varTheta_0$ increases further, the exit angle decreases, and $L_{\textrm{att},1}$, which is still about $1.44~\upmu\textrm{m}$ at $\varTheta_0=89^\circ$, shortens approximately in proportion to $\sin\alpha$. Once $L_{\textrm{att},1}$ becomes smaller than the depth of the electrons, the photon rate is strongly reduced, already within the absorption-limited regime. The transition to the evanescence-limited regime is seen in Fig.~\ref{Figure2}(d): below $\varTheta_0^*$, $L_{\textrm{att},1}$ follows the absorption length $L_{\textrm{abs}}$ of Eq.~(\ref{e10}), whereas beyond $\varTheta_0^*$, it departs from $L_{\textrm{abs}}$ and gradually approaches the evanescence length $L_{\textrm{ev}}$, so that PXR generation is confined to a surface layer of a few nanometers. The EAD geometry thus provides a favorable configuration for a high photon rate~\cite{EAD1,EAD2}, but the photon rate remains high over a broad range of cutting angles within the absorption-limited regime.

\subsection{Electrons at the surface: averaging of near-surface features}\label{subsec3B}
When the electrons move exactly along the crystal surface ($z_0=a_0=0$), the photon rate is lower than for electrons traveling inside the crystal, as seen by comparing Figs.~\ref{Figure4}(a) and~\ref{Figure4}(b) with Figs.~\ref{Figure2}(a) and~\ref{Figure2}(b), although the absorption along the exit path is reduced. For a single electron at the surface, the contributions of the two Bloch modes, $\boldsymbol{E}_{g1s}$ and $\boldsymbol{E}_{g2s}$, and of the specularly diffracted field in vacuum, $\boldsymbol{E}^{(\textrm{sp})}_{gs}$, become comparable, and the interference between the two Bloch modes is destructive [see Fig.~\ref{Figure4}(c)], which reduces the total photon number. In addition, the single-electron photon number exhibits a narrow peak in the grazing-diffraction (GD) geometry at $\varTheta_0\approx89.81^\circ$ [see the inset of Fig.~\ref{Figure4}(a)]. This peak occurs precisely at the critical cutting angle $\varTheta_0^*$ given by Eq.~(\ref{e12}), where the attenuation length $L_{\textrm{att},1}$ departs from the corresponding absorption length $L_{\textrm{abs}}$ [see Fig.~\ref{Figure2}(d)].  It marks the crossover between the absorption-limited and evanescence-limited regimes and is the PXR counterpart of the Yoneda peak observed for external x-ray beams~\cite{Yoneda-peak}.
\begin{figure}[t]
\centering
\includegraphics[width=8.6cm,keepaspectratio,clip]{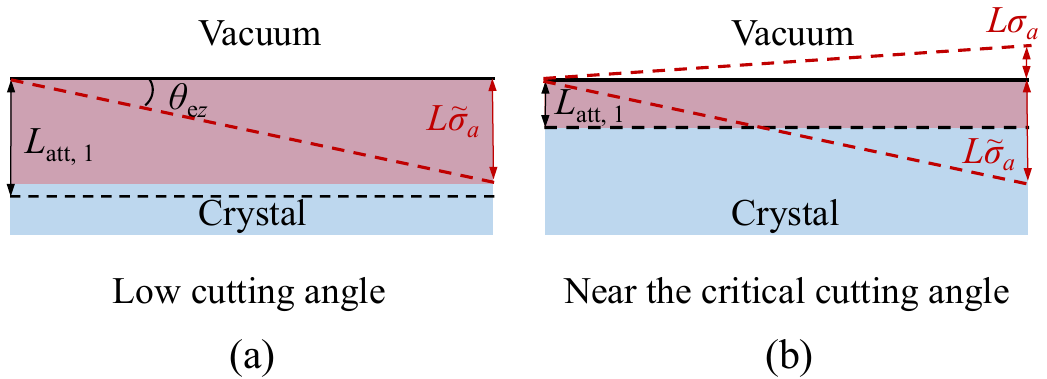}
\caption{Sketch of the generation regions of the CW-PXR photon rate, comparing the attenuation lengths of the diffracted fields with the transverse excursion of the electrons along the crystal of length $L$. The red regions indicate where PXR is generated inside the crystal, within the attenuation length $L_{\textrm{att},1}$ of the dominant diffracted wave $\boldsymbol{E}_{g1s}$. The corresponding region in vacuum, within the decay length $(k_0\eta)^{-1}\leqslant\gamma/k_0$ of $\boldsymbol{E}^{(\textrm{sp})}_{gs}$, is not shown. The transverse excursions of the electrons are $L\tilde{\sigma}_a$ inside the crystal, including multiple scattering, and $L\sigma_a$ in vacuum. (a) Low cutting angles in the absorption-limited regime: $L_{\textrm{att},1}$ is comparable to $L\tilde{\sigma}_a$, so that the effective interaction length is limited partly by the crystal length. (b) Cutting angles near the critical value $\varTheta_0^*$: $L_{\textrm{att},1}\ll L\tilde{\sigma}_a$, so that both the fraction of electrons within the generation region and their effective interaction length decrease. In vacuum, $(k_0\eta)^{-1}\leqslant\gamma/k_0\ll L\sigma_a$ for both (a) and (b). Lengths are not to scale. For the parameters used here, $L_{\textrm{att},1}$ amounts to several tens of micrometers in (a) and to a fraction of a micrometer in (b), compared with $L\tilde{\sigma}_a\approx70~\upmu\textrm{m}$, whereas $\gamma/k_0\approx60~\textrm{nm}$ compared with $L\sigma_a\approx10~\upmu\textrm{m}$.}
\label{Figure3}
\end{figure}

For the CW electron beam, these near-surface features disappear, and $\boldsymbol{E}_{g1s}$ again dominates, as shown in Fig.~\ref{Figure4}(b). The GD peak is still present in the contribution of $\boldsymbol{E}^{(\textrm{sp})}_{gs}$ [see the inset of Fig.~\ref{Figure4}(b)], but this contribution is negligible compared with the total, so that no peak appears in the total photon rate. Likewise, the contributions of $\boldsymbol{E}_{g2s}$ and of the interference between the two Bloch modes, which also exhibit the GD peak, are about five orders of magnitude smaller than that of $\boldsymbol{E}_{g1s}$, as shown by the decomposition in Fig.~\ref{Figure4}(d). These contributions arise only from electrons within a thin layer at the surface, of the order of the decay length $(k_0\eta)^{-1}\leqslant\gamma/k_0\approx60~\textrm{nm}$ of the field in vacuum and the attenuation length $L_{\textrm{att},2}$ of a few nanometers in the crystal [see Fig.~\ref{Figure2}(c)]. This layer is much thinner than the beam size $\sigma_t=2~\upmu\textrm{m}$, and the electrons cross it along the crystal owing to their angular spread, with transverse excursions of about $L\sigma_a\approx10~\upmu$m in vacuum and $L\tilde{\sigma}_a\approx70~\upmu$m in the crystal. Only a small fraction of the electrons therefore contributes to these features.

Although all diffracted fields, including $\boldsymbol{E}_{g1s}$, are enhanced at the surface near $\varTheta_0^*$~\cite{SPMRPRA}, the contribution of $\boldsymbol{E}_{g1s}$ also shows no peak. Near $\varTheta_0^*$, $L_{\textrm{att},1}$ decreases rapidly [see Fig.~\ref{Figure2}(d)] and becomes much shorter than $L\tilde{\sigma}_a$, so that both the fraction of electrons within the attenuation length $L_{\textrm{att},1}$ below the surface and their effective interaction length, of about $L_{\textrm{att},1}/\tilde{\sigma}_a$, decrease, as depicted in Fig.~\ref{Figure3}(b), which outweighs this enhancement. The maximal decay length $\gamma/k_0$ of $\boldsymbol{E}^{(\textrm{sp})}_{gs}$, in contrast, is independent of the cutting angle, so that the GD peak survives in its contribution, which, however, is sampled by only a small fraction of the CW electrons. For microbunched XFEL beams, the decay length can be nearly ten times longer owing to the higher electron energy, and the electrons travel above the surface within it over the entire crystal length owing to their small angular spread, so that the GD peak survives and determines the optimum geometry~\cite{SPMRPRA}. For CW electron beams, in contrast, the photon rate is governed by electrons inside the crystal that couple only to the weakly attenuated mode $\boldsymbol{E}_{g1s}$, which confirms that the single-Bloch-mode treatment of previous works~\cite{EAD1,SPXR,PMR} remains valid for CW electron beams over the full range of cutting angles, including the vicinity of the critical cutting angle.
\begin{figure}[t]
\centering
\includegraphics[width=8.5cm,keepaspectratio,clip]{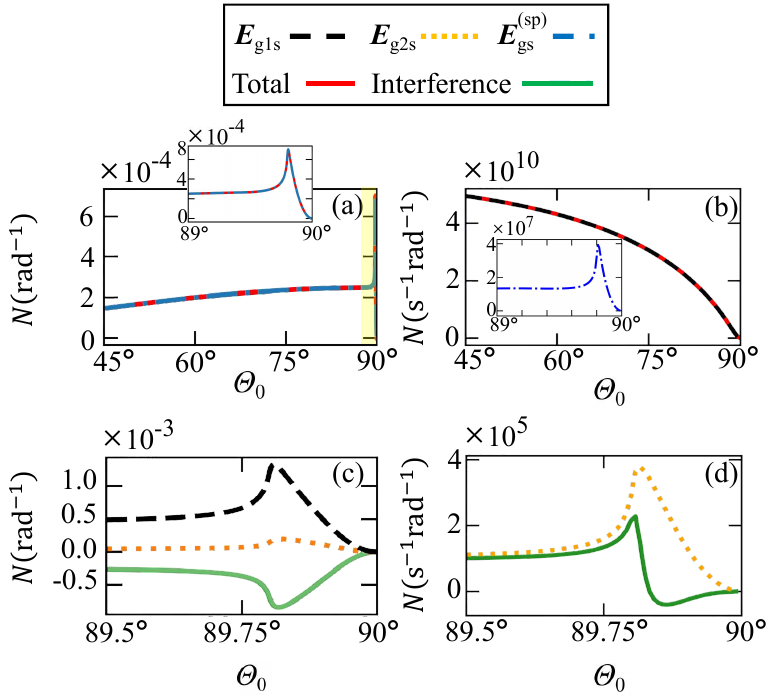}
\caption{(a), (b) Cutting-angle dependence of the PXR photon number for a single electron at the crystal surface, $z_0=0$ (a), and of the photon rate for a CW electron beam centered at the surface, $a_0=0$ (b). The red solid lines show the total value. For the single electron, the total value is dominated by the specularly diffracted wave $\boldsymbol{E}^{(\textrm{sp})}_{gs}$ (blue dash-dotted line), whereas for the CW electron beam, it is dominated by the diffracted wave $\boldsymbol{E}_{g1s}$ (black dashed line). The inset in (a) shows an enlarged view of the range $89^{\circ}\leqslant\varTheta_0\leqslant90^{\circ}$ (shaded region), and the inset in (b) shows the contribution of $\boldsymbol{E}^{(\textrm{sp})}_{gs}$ for the CW electron beam. In both insets, a peak appears at the critical cutting angle $\varTheta^*_0=89.81^{\circ}$. (c), (d) Contributions of the strongly attenuated Bloch mode $\boldsymbol{E}_{g2s}$ and of the interference between the two Bloch modes for $89^{\circ}\leqslant\varTheta_0\leqslant90^{\circ}$, for the single electron (c) and the CW electron beam (d). For the single electron, these contributions are comparable to that of $\boldsymbol{E}_{g1s}$, whereas for the CW electron beam, they are about five orders of magnitude lower. All other parameters are the same as in Fig.~\ref{Figure2}.}
\label{Figure4}
\end{figure}

\begin{figure}[t]
\centering
\includegraphics[width=8.5cm,keepaspectratio,clip]{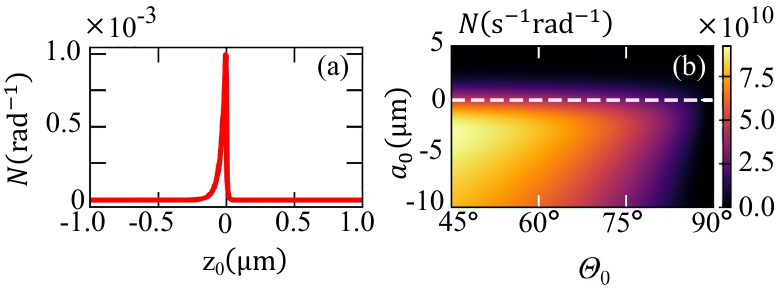}
\caption{(a) Single-electron PXR photon number as a function of the electron position $z_0$ at $\varTheta_0=89^\circ$, where $z_0<0$ and $z_0>0$ correspond to the crystal and the vacuum, respectively. The photon number decays over the attenuation length $L_{\textrm{att},1}\approx1.44~\upmu\textrm{m}$ inside the crystal and over the much shorter decay length $(k_0\eta)^{-1}\leqslant\gamma/k_0\approx60~\textrm{nm}$ in vacuum. (b) Photon rate of CW-PXR as a function of the cutting angle $\varTheta_0$ and the beam position $a_0$. The photon rate is highest for beams centered about $3~\upmu\textrm{m}$ inside the crystal and decreases with increasing $\varTheta_0$ and with increasing distance of the beam from the surface. All other parameters are the same as in Fig.~\ref{Figure2}.}
\label{Figure5}
\end{figure}

\subsection{Dependence on the beam position}\label{subsec3C}
Figure~\ref{Figure5}(a) shows the dependence of the single-electron PXR photon number on the electron position $z_0$ at $\varTheta_0=89^{\circ}$. As the electron moves from the crystal surface into the vacuum, the photon number drops abruptly, by approximately one order of magnitude relative to its surface value. For $z_0>0$, PXR generation is governed by the specularly diffracted field $\boldsymbol{E}^{(\mathrm{sp})}_{gs}$, which decays over a length of at most $\gamma/k_0\approx60~\mathrm{nm}$, much shorter than the attenuation length $L_{\textrm{att},1}\approx1.44~\upmu\mathrm{m}$ of $\boldsymbol{E}_{g1s}$ inside the crystal at this cutting angle. This pronounced asymmetry makes PXR generation highly sensitive to the transverse position of the electron near the crystal surface. Since the vacuum decay length $(k_0\eta)^{-1}$ increases with the electron energy, the contribution of electrons traveling in vacuum becomes dominant only for high-energy XFEL beams~\cite{SPMRPRA}, as discussed in Sec.~\ref{subsec3B}.

For a CW electron beam, the finite transverse size $\sigma_t$ smooths out the sharp near-surface feature of the single-electron result, and a substantial photon rate persists even when the beam axis lies slightly outside the surface, since part of the beam profile still overlaps the crystal. Figure~\ref{Figure5}(b) shows the photon rate of the CW electron beam as a function of $\varTheta_0$ and $a_0$. The high-photon-rate region forms a ridge centered at $a_0\approx-3.1~\upmu\textrm{m}$, about $1.5\sigma_t$ inside the crystal, where the beam lies almost entirely inside the crystal while remaining well within the attenuation length $L_{\textrm{att},1}$. The photon rate decreases as $|a_0|$ increases, slowly into the crystal owing to the additional attenuation and rapidly into the vacuum, reflecting the asymmetry of Fig.~\ref{Figure5}(a). Along $\varTheta_0$, the ridge reproduces the gradual decrease with $\varTheta_0$ found in Fig.~\ref{Figure2}(b). The extended high-photon-rate region thus indicates a large tolerance to both the orientation of the diffraction planes and the beam position, which may facilitate experimental implementation.

\section{Photon-energy dependence: Tunability and absorption-edge effects}\label{sec4}
In Sec.~\ref{sec3}, we fixed the Bragg energy of the Si (400) reflection at $\hbar\omega_{\textrm{B}}=6.45~\textrm{keV}$, for which $\theta_{\textrm{B}}=45^\circ$ and the EAD geometry is accessible, and examined the dependence of the CW-PXR photon rate on the cutting angle $\varTheta_0$ and the beam position $a_0$ across the two regimes. In this section, we include the Bragg energy as an additional variable and investigate the dependence of the photon rate on $(\hbar\omega_{\textrm{B}},\varTheta_0,a_0)$. This dependence is relevant to applications requiring x rays at specific photon energies, such as spectroscopy and imaging near absorption edges. It also tests the two-regime picture of Sec.~\ref{subsec2D}: away from absorption edges, the critical cutting angle is independent of the photon energy, whereas near an absorption edge of the radiator, it becomes energy dependent.

\begin{figure}[t]
\centering
\includegraphics[width=8.5cm,keepaspectratio,clip]{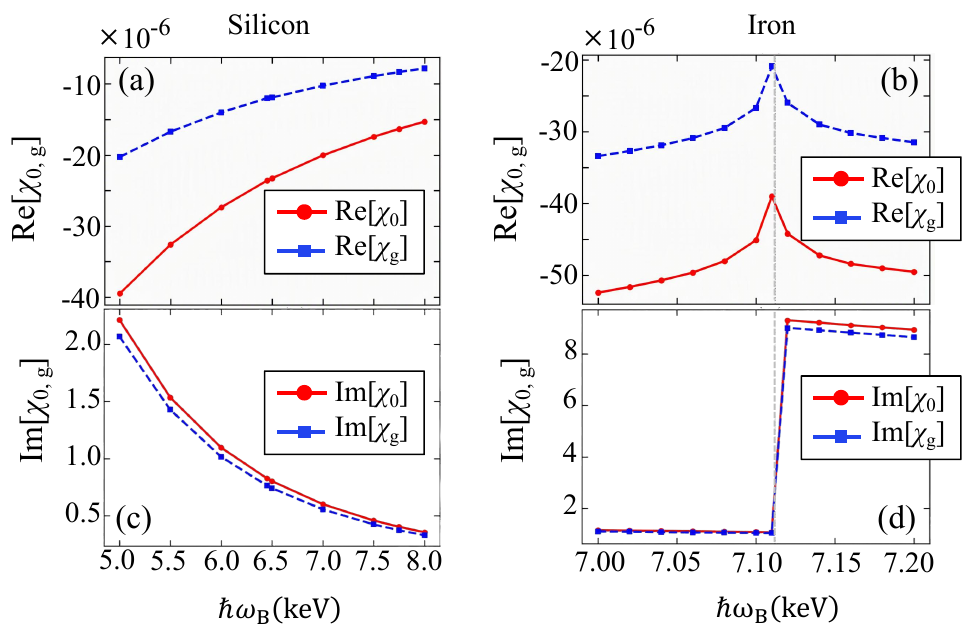}
\caption{Fourier components $\chi_0$ and $\chi_g$ of the electric susceptibility as functions of photon energy for the Si (400) reflection [(a), (c)] and the Fe (110) reflection [(b), (d)]. (a), (b) Real parts; (c), (d) imaginary parts. The vertical dashed lines in (b) and (d) mark the Fe K-absorption edge at $7.112~\textrm{keV}$. The Si K-absorption edge at $1.839~\textrm{keV}$ lies outside the energy range shown. The data are taken from the x-ray database~\cite{Susceptibility-Database}.}
\label{Figure6}
\end{figure}

Since the x-ray optical response of a crystal changes markedly near an atomic absorption edge, the photon rate can be expected to vary strongly when the Bragg energy is tuned across an absorption edge of the radiator crystal itself. This situation arises for many radiator crystals heavier than silicon, whose absorption edges lie in the hard x-ray range. To examine it, we compare the CW-PXR photon rate from a silicon crystal with that from an iron crystal. For the silicon crystal, we retain the (400) reflection of Sec.~\ref{sec3} and consider Bragg energies up to $8~\textrm{keV}$, starting from the lowest energy accessible at the given cutting angle. For the iron crystal, we consider the (110) reflection over $7~\textrm{keV}\leqslant\hbar\omega_{\textrm{B}}\leqslant8~\textrm{keV}$, which encompasses the Fe K-absorption edge at $7.112~\textrm{keV}$. The corresponding susceptibilities~\cite{Susceptibility-Database} are shown in Fig.~\ref{Figure6}. At a fixed cutting angle, the Bragg energy is tuned by rotating the crystal about its surface normal, which changes the azimuth $\varPsi_0$ of $\boldsymbol{g}$ relative to $\boldsymbol{v}$ while leaving the electron trajectory parallel to the surface and $a_0$ unchanged. The detector is then placed in the corresponding emission direction, specified by $(\theta_0,\phi_0)$ through Eq.~(\ref{e1}).

\subsection{Photon-energy tuning beyond the EAD geometry}\label{subsec4A}
\begin{figure}[t]
\centering
\includegraphics[width=8.6cm,keepaspectratio,clip]{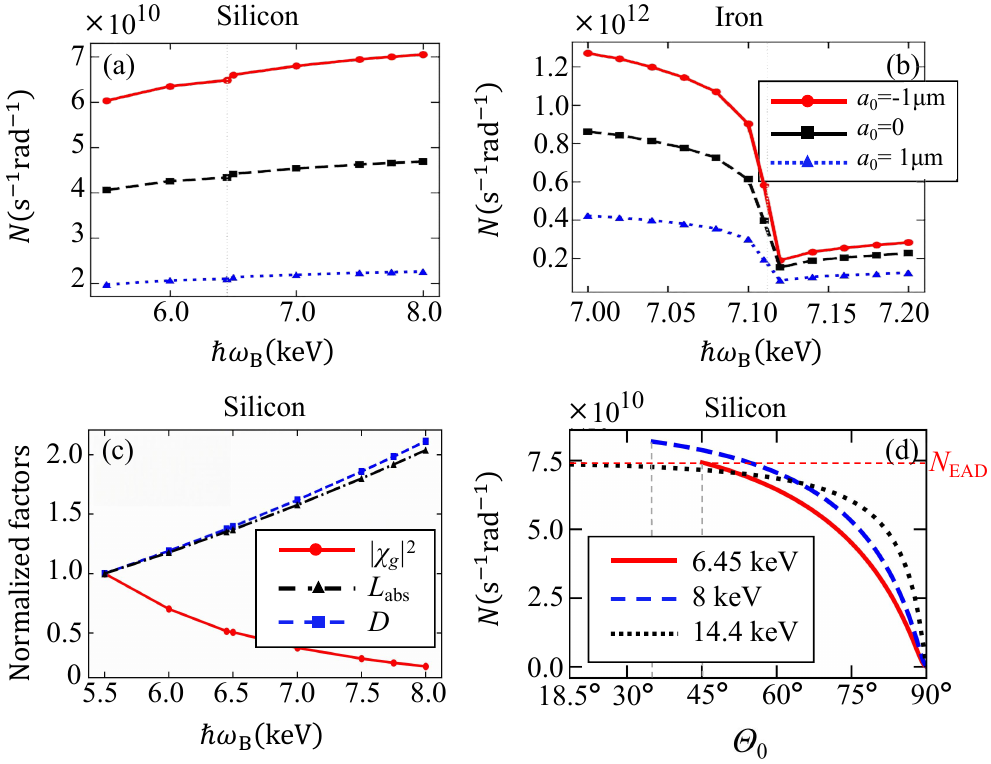}
\caption{(a), (b) Bragg-energy dependence of the CW-PXR photon rate for the Si (400) reflection (a) and the Fe (110) reflection (b) at $\varTheta_0=60^\circ$ for beam positions: $a_0=1~\upmu\textrm{m}$ (blue dashed lines with triangles), $a_0=0$ (black solid lines with squares), and $a_0=-1~\upmu\textrm{m}$ (red solid lines with circles). (c) For the Si (400) reflection at $\varTheta_0=60^\circ$, Bragg-energy dependence of $|\chi_g|^2$, the Doppler factor $D=1/(1-\cos2\theta_{\textrm{B}})$, and the absorption length $L_{\textrm{abs}}$, normalized to their respective values at $\hbar\omega_{\textrm{B}}=5.5~\textrm{keV}$. (d) Cutting-angle dependence of the CW-PXR photon rate for the Si (400) reflection at $a_0=-1~\upmu\textrm{m}$ and Bragg energies, $\hbar\omega_{\textrm{B}}=6.45~\textrm{keV}$ (EAD energy), $8~\textrm{keV}$, and $14.4~\textrm{keV}$. Each curve starts at the lowest accessible cutting angle, $\varTheta_0=\theta_{\textrm{B}}\approx45^\circ$, $34.8^\circ$, and $18.5^\circ$, respectively. The red dashed line indicates the photon rate $N_{\textrm{EAD}}\approx7.44\times10^{10}~\textrm{s}^{-1}\textrm{rad}^{-1}$ of the EAD geometry at $6.45~\textrm{keV}$ and $\varTheta_0=45^\circ$. All other parameters are the same as in Fig.~\ref{Figure2}.}
\label{Figure7}
\end{figure}

Figure~\ref{Figure7}(a) shows the CW-PXR photon rate from the Si crystal as a function of $\hbar\omega_{\textrm{B}}$ for $\varTheta_0=60^{\circ}$ and electron-beam positions $a_0=0$ and $a_0=\pm1~\upmu\mathrm{m}$. We choose $\varTheta_0=60^\circ$ as a representative cutting angle beyond the EAD geometry. At this cutting angle, the photon rate at the EAD energy remains close to $N_{\textrm{EAD}}$ [see Fig.~\ref{Figure2}(b)], and the accessible Bragg-energy range, which starts at $\hbar\omega_{\textrm{B}}=\hbar gc/(2\sin\varTheta_0)\approx5.27~\textrm{keV}$, extends below and above the EAD energy and covers the K-absorption edge of Fe. Since $\varTheta_0=60^\circ$ lies far below the critical cutting angle, which for Si is independent of the photon energy in this range, PXR generation is absorption limited throughout. The photon rate varies smoothly with $\hbar\omega_{\textrm{B}}$ and increases moderately toward higher Bragg energies. This reflects the smooth energy dependence of $\chi_{0}$ and $\chi_{g}$ [see Figs.~\ref{Figure6}(a) and~\ref{Figure6}(c)], since this range lies far above the Si K-absorption edge at $1.839~\textrm{keV}$. The moderate increase results from three competing factors, analyzed in Fig.~\ref{Figure7}(c): the Doppler factor $1/(1-\cos2\theta_{\textrm{B}})$ in Eq.~(\ref{e7}), which grows as $\theta_{\textrm{B}}$ decreases with increasing photon energy; the absorption-limited generation depth $L_{\textrm{abs}}$, which increases as the absorption of Si decreases with photon energy; and the diffraction strength $|\chi_g|^2\propto\omega_{\textrm{B}}^{-4}$, which governs the angle-integrated photon rate and decreases with photon energy. The photon rate remains of the order of $10^{10}~\mathrm{s}^{-1}\textrm{rad}^{-1}$ throughout this range.

For the Si (400) reflection, the EAD geometry, in which the PXR is emitted along the surface normal, exists only at $\hbar\omega_{\textrm{B}}=6.45~\textrm{keV}$. At this Bragg energy, the photon rate at $(\varTheta_0,a_0)=(60^\circ,-1~\upmu\textrm{m})$ is $N\approx6.45\times10^{10}~\mathrm{s}^{-1}\textrm{rad}^{-1}$, slightly lower than $N_{\textrm{EAD}}\approx7.44\times10^{10}~\mathrm{s}^{-1}\textrm{rad}^{-1}$ at $(\varTheta_0,a_0)=(45^\circ,-1~\upmu\textrm{m})$, consistent with the weak decrease with increasing $\varTheta_0$ found in Sec.~\ref{sec3} [see Figs.~\ref{Figure2}(b) and~\ref{Figure5}(b)]. However, this reduction is offset at higher Bragg energies: at $\hbar\omega_{\textrm{B}}=8~\textrm{keV}$, the photon rate at $(60^\circ,-1~\upmu\textrm{m})$ reaches $N\approx7.06\times10^{10}~\mathrm{s}^{-1}\textrm{rad}^{-1}$, comparable to $N_{\textrm{EAD}}$. Figure~\ref{Figure7}(d) further shows that, at Bragg energies above the EAD energy, the photon rate exceeds $N_{\textrm{EAD}}$ over a broad range of cutting angles, for example $\theta_{\textrm{B}}\leqslant\varTheta_0\lesssim54.4^\circ$ at $8~\textrm{keV}$, with its maximum at the lowest accessible cutting angle $\varTheta_0=\theta_{\textrm{B}}\approx34.8^{\circ}$. Figure~\ref{Figure7}(d) also shows the photon rate at $\hbar\omega_{\textrm{B}}=14.4~\textrm{keV}$, the M\"ossbauer transition energy of $^{57}$Fe. As at $8~\textrm{keV}$, the maximum is reached at the lowest accessible cutting angle, $\varTheta_0=\theta_{\textrm{B}}\approx18.5^{\circ}$, and the photon rate remains comparable to $N_{\textrm{EAD}}$ over the broad range $\theta_{\textrm{B}}\leqslant\varTheta_0\lesssim60^\circ$.

Photon rates comparable to, and even exceeding, that of the EAD geometry for the same angular acceptance can therefore be achieved over a range of Bragg energies and cutting angles, rather than only at the single EAD energy. Tuning the Bragg energy thus offsets the reduction of the photon rate associated with departing from the EAD geometry, without changing the crystal or the diffraction planes. Since the critical cutting angle of Si is independent of the photon energy in this range, the generation regime is preserved throughout the tuning, so that the photon rate depends on the Bragg energy only through the smooth factors discussed above. 

For the Fe crystal at $\varTheta_0=60^\circ$, as shown in Fig.~\ref{Figure7}(b), the photon rate drops sharply across the K-absorption edge and remains suppressed over the entire range above it. Since this cutting angle lies far below the critical cutting angle of Fe, PXR generation is absorption limited, and the generation depth is given by the absorption depth $L_{\textrm{abs}}\propto1/\chi''_{\textrm{eff}}$ of Eq.~(\ref{e10}). For the first Bloch mode, $L_{\textrm{abs}}$ amounts to $90.2~\upmu\textrm{m}$ at $7.11~\textrm{keV}$, just below the edge, and to $12.7~\upmu\textrm{m}$ at $7.12~\textrm{keV}$, just above it, a reduction by a factor of about $7$. The photon rate therefore scales approximately inversely with $\chi''_{\textrm{eff}}$, so that the step of $\chi''_0$ and $\chi''_g$ at the edge in Fig.~\ref{Figure6}(d) translates into a broadband suppression of the photon rate above the K-absorption edge. As shown in Sec.~\ref{subsec4B}, this behavior changes qualitatively near grazing diffraction, in the evanescence-limited regime.

The contrast between the Bragg-energy dependences of the CW-PXR photon rate from the two crystals also bears on potential applications. A radiator whose own absorption edge coincides with the edge used for imaging, such as an Fe crystal for imaging of Fe, would introduce a step in the source intensity across that edge. In contrast, since Si has no absorption edge in this range, the photon rate at $(\varTheta_0,a_0)=(60^\circ,-1~\upmu\textrm{m})$ varies by less than $2\%$ within $\pm50~\textrm{eV}$ of the K-absorption edges of Fe ($7.112~\textrm{keV}$) and Co ($7.709~\textrm{keV}$). This makes it suitable for K-edge subtraction imaging of these elements, which has been demonstrated with PXR sources~\cite{PXR-substraction-imaging}. Images recorded just below and just above the edge are then obtained with nearly equal source intensity, which reduces the need for energy-dependent flux normalization. Switching between the two energies requires only a small azimuthal rotation of the crystal: for the Si (400) reflection at $\varTheta_0=60^\circ$, a change of the Bragg energy by $100~\textrm{eV}$ near the Fe K-absorption edge corresponds to $\Delta\varPsi_0\approx0.88^\circ$. This application benefits from low cutting angles, where the photon rate from Si, or from other crystals without an absorption edge in the relevant energy range, is highest.

\subsection{Absorption-edge signatures of the two regimes}\label{subsec4B}
At low cutting angles, such as $\varTheta_0=60^\circ$ in Sec.~\ref{subsec4A}, PXR generation in both the Si and Fe crystals is absorption limited. To examine the evanescence-limited regime and its interplay with an absorption edge, we now turn to cutting angles near grazing diffraction. According to the criterion of Sec.~\ref{subsec2D}, the regime is set by the ratio $g\cos\varTheta_0/k_{\textrm{c}}$. Near an absorption edge, $k_{\textrm{c}}$ becomes energy dependent, since the anomalous-dispersion correction $\Delta f'$ to the scattering factor reduces $|\chi'_0|$, as shown in Fig.~\ref{Figure6}(b). For the Fe (110) reflection, the critical cutting angle accordingly shifts from $\varTheta_0^*\approx89.5^\circ$ away from the edge to $\varTheta_0^*\approx89.64^\circ$ at its K-absorption edge.

\begin{figure}[t]
\centering
\includegraphics[width=8.6cm,keepaspectratio,clip]{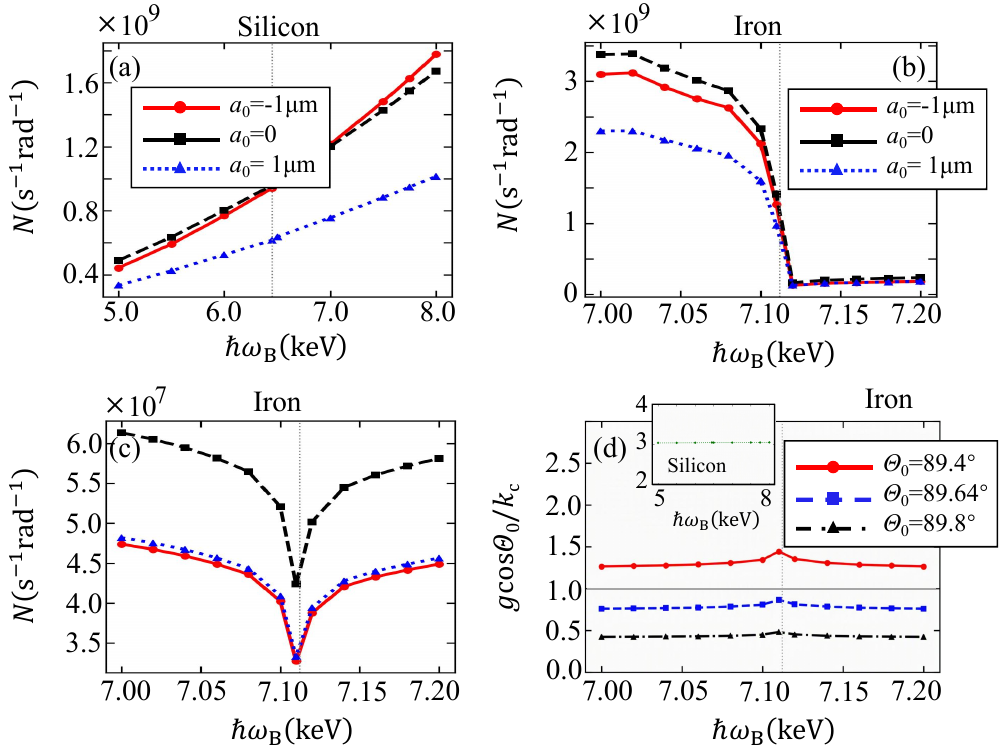}
\caption{(a), (b) Bragg-energy dependence of the CW-PXR photon rate for the Si (400) reflection (a) and the Fe (110) reflection (b) at $\varTheta_0=89.4^\circ$, for beam positions $a_0=1~\upmu\textrm{m}$ (blue dashed lines with triangles), $a_0=0$ (black solid lines with squares), and $a_0=-1~\upmu\textrm{m}$ (red solid lines with circles). (c) Same as (b), but at $\varTheta_0=89.8^\circ$. (d) Bragg-energy dependence of the ratio $g\cos\varTheta_0/k_{\textrm{c}}$ for the Fe (110) reflection at $\varTheta_0=89.4^\circ$, $\varTheta_0=89.64^\circ$, and $89.8^\circ$, where $k_{\textrm{c}}$ is evaluated from the energy-dependent $\chi'_0$. The cutting angle $89.64^\circ$ equals the critical cutting angle at the Fe K-absorption edge, so that the ratio approaches unity at the edge. Values above and below the horizontal line at unity correspond to the absorption-limited and evanescence-limited regimes, respectively. The inset shows the ratio for the Si (400) reflection at $\varTheta_0=89.4^\circ$. The vertical dashed lines in (b)–(d) mark the Fe K-absorption edge at $7.112~\textrm{keV}$. All other parameters are the same as in Fig.~\ref{Figure2}.}
\label{Figure8}
\end{figure}

Figures~\ref{Figure8}(a) and~\ref{Figure8}(b) show the CW-PXR photon rates from the Si and Fe crystals at $\varTheta_0=89.4^{\circ}$. For both crystals, the Bragg-energy dependence remains qualitatively similar to that at $\varTheta_0=60^\circ$ shown in Figs.~\ref{Figure7}(a) and~\ref{Figure7}(b), although the photon rates are reduced to the order of $10^{9}~\textrm{s}^{-1}\textrm{rad}^{-1}$. For the Si crystal, the ratio $g\cos\varTheta_0/k_{\textrm{c}}\approx3$ over the entire energy range [see the inset of Fig.~\ref{Figure8}(d)], reflecting the energy independence of $\varTheta_0^*$, so that PXR generation remains absorption limited. For the Fe crystal, the ratio increases near the K-absorption edge but remains above unity throughout, with a minimum of about 1.2 away from the edge in Fig.~\ref{Figure8}(d). PXR generation therefore also remains absorption limited, and the step of $\chi''_0$ at the edge again produces a broadband suppression of the photon rate above the edge.

As $\varTheta_0$ increases further, the exit angle approaches and eventually falls below the critical angle $\theta_{\textrm{c}}$. For the Fe crystal at $\varTheta_0=89.8^{\circ}$, the ratio $g\cos\varTheta_0/k_{\textrm{c}}$ remains well below unity, ranging from about $0.42$ away from the K-absorption edge to about 0.56 at the edge in Fig.~\ref{Figure8}(d), so that PXR generation is evanescence limited throughout the energy range considered. The Bragg-energy dependence of the photon rate then changes qualitatively, as plotted in Fig.~\ref{Figure8}(c). Although the photon rate is reduced to the order of $10^{7}~\textrm{s}^{-1}\textrm{rad}^{-1}$, the edge no longer produces a broadband suppression but a nearly symmetric dip centered at the edge. Since the decay of the evanescent wave is set by refraction rather than absorption, the step of $\chi''_0$ at the edge leaves the generation depth nearly unchanged, and the photon rate recovers above the edge. The localized dip is instead associated mainly with the variation of the real part of the susceptibility through the anomalous-dispersion correction $\Delta f'$, and its nearly symmetric profile mirrors the dip of $|\chi'_0|$ at the edge, as can be observed by comparing Figs.~\ref{Figure6}(b) and~\ref{Figure8}(c).

These results illustrate a property specific to PXR in the grazing-incidence geometry. Since the normal component of the PXR wave vector is fixed by the lattice, $k_0\sin\alpha=g\cos\varTheta_0$, the generation depth in the evanescence-limited regime is set by the cutting angle and, away from resonances of the crystal susceptibility, remains unchanged over the entire tuning range of the Bragg energy. Only near such a resonance, as shown here for the Fe K-absorption edge, does the critical cutting angle shift, from about $89.5^\circ$ to $89.64^\circ$. At $\varTheta_0=89.64^\circ$, the ratio $g\cos\varTheta_0/k_{\textrm{c}}$ accordingly just approaches unity at the edge in Fig.~\ref{Figure8}(d). For cutting angles between these two values, the absorption edge would switch PXR generation from the evanescence-limited to the absorption-limited regime within a narrow energy range around the edge. In the absorption-limited regime, in contrast, the generation depth follows $\chi''_{\textrm{eff}}$ and changes abruptly at the edge, which gives rise to the different signatures of the edge in the two regimes. This energy independence of the evanescence-limited generation depth, discussed in Sec.~\ref{subsec2D}, distinguishes PXR from grazing-incidence techniques based on external x-ray beams.

\section{Conclusion and outlook}\label{sec5}
We have systematically studied PXR generated by a CW electron beam moving parallel to and close to a crystal surface, covering the full range of accessible Bragg diffraction geometries. Using the two-wave dynamical diffraction theory with four-wave boundary conditions and averaging over the CW-beam phase space, we have shown that PXR generation falls into two regimes, absorption limited and evanescence limited, set by the exit angle of the PXR relative to the critical angle of total external reflection. Since the lattice fixes the normal component of the PXR wave vector, the critical cutting angle separating these two regimes is determined by the crystal and the reflection alone, and is independent of the photon energy away from absorption edges. 

The CW-PXR photon rate is highest at the lowest accessible cutting angle, which equals the Bragg angle. At this minimal cutting angle, the generation depth of PXR in the absorption-limited regime is largest, and the optimum beam position lies a few micrometers inside the crystal. Near the critical cutting angle, the surface enhancement of the diffracted fields gives rise to the grazing-diffraction (GD) peak of the single-electron PXR. For CW electron beams, however, this peak and the interference between the Bloch modes are averaged out. At the crossover to the evanescence-limited regime, both the attenuation length of the dominant Bloch mode inside the crystal and the decay length of the diffracted wave in vacuum are much shorter than the transverse excursion of the electrons. The single-Bloch-mode approximation, previously applied only to the EAD geometry, thus remains valid for CW-PXR over the full range of cutting angles. Beyond the critical cutting angle, CW-PXR generation is confined to a nanometer-thin surface layer in the evanescence-limited regime, and the photon rate drops by orders of magnitude. The optimum geometry of CW-PXR therefore differs substantially from that of superradiant PXR from microbunched XFEL electron beams, owing to their different parameter regimes.

Although the EAD geometry exists only at a single Bragg energy for a given reflection, photon rates comparable to it are maintained over broad ranges of cutting angles and Bragg energies in the absorption-limited regime. At low cutting angles, the generation depth of tens of micrometers is comparable to the transverse excursion of the electrons along the crystal, so that the effective interaction length is limited partly by the crystal length, and the photon rate thus decreases only gradually with the cutting angle. When the Bragg energy is tuned by rotating the crystal about its surface normal, the energy independence of the critical cutting angle preserves the generation regime, so that PXR retains its tunability without a substantial loss of photon rate.

Near an absorption edge of the crystal, the anomalous dispersion shifts the critical cutting angle, and the two regimes leave distinct imprints on the Bragg-energy dependence of the CW-PXR photon rate: a broadband suppression above the edge in the absorption-limited regime, where the generation depth follows the absorptive part of the susceptibility, and a localized dip in the evanescence-limited regime, where it is set by refraction and thus by the dispersive part of the susceptibility. These qualitatively different signatures allow the generation regime of CW-PXR to be identified experimentally.

Microbunched electron beams provide superradiantly enhanced PXR but are available at only a few XFEL facilities. In contrast, CW electron beams are widely available, can drive a PXR source operated as a dedicated instrument, and provide a stable, quasi-continuous photon flux suited to energy-resolved single-photon counting in x-ray imaging and spectroscopy. CW-PXR is thus complementary to superradiant PXR at XFEL facilities. For CW-PXR sources, the gradual cutting-angle dependence in the absorption-limited regime relaxes the requirements on crystal preparation, and relatively high photon rates remain available over a broad Bragg-energy range, including the 14.4-keV M\"ossbauer transition of $^{57}$Fe. A radiator crystal without absorption edges in the operating range, such as Si, delivers a nearly constant photon rate across the K-absorption edges of Fe and Co, which, together with energy switching by a small azimuthal rotation of the crystal, makes it attractive for K-edge subtraction imaging. Moreover, since the evanescence-limited regime reduces the reabsorption of the emitted radiation, it may benefit schemes based on strong and narrow resonances of the radiator, such as nuclear resonances. A quantitative comparison with experiments will require including surface roughness, near-edge fine structure, the detector acceptance, energy resolution, and electrons crossing the surface within the interaction length. 

\section*{ACKNOWLEDGMENTS}
The authors are grateful to C.~H.~Keitel and J.~Evers for their critical reading of the manuscript. J.~D. gratefully acknowledges financial support from and hospitality at the Max-Planck-Institut f\"ur Kernphysik and thanks C.~H.~Keitel for the opportunity to join his division. J.~D. also thanks the IISER-MPG Master's Internship Program and the Indian Institute of Science Education and Research (IISER) Bhopal. Part of this work will be included in the Master's thesis of J.~D.

\section*{DATA AVAILABILITY}
There are no publicly available research data or software supporting this manuscript. Requests for further information or data
should be sent to the authors.

\appendix
\section*{APPENDIX: GENERAL EXPRESSION FOR THE PXR PHOTON RATE FROM A CW ELECTRON BEAM}
\label{Appendix}
\stepcounter{section}

As in the single-electron case of Sec.~\ref{subsec2C}, the angular distribution of the $s$-polarized photon rate generated by a CW electron beam can be decomposed into three types of contributions:
\begin{align}
\frac{\partial^2 N_s^{(\textrm{CW})}}{\partial \theta_x\partial\theta_y}=\sum_{\mu=1,2}\frac{\partial^2 N^{-}_{\mu s}}{\partial \theta_x \partial \theta_y}
+\frac{\partial^2 N^{-}_{12,s}}{\partial \theta_x \partial \theta_y}
+\frac{\partial^2 N^{+}_s}{\partial\theta_x\partial \theta_y},
\label{A1}
\end{align}
where the superscripts ``$-$'' and ``$+$'' denote the contributions of electrons in the crystal ($z_0\leqslant0$) and in vacuum ($z_0\geqslant0$), respectively. The first term describes the individual contributions of the diffracted waves $\boldsymbol{E}_{\boldsymbol{g}\mu s}$, the second accounts for the interference between $\boldsymbol{E}_{\boldsymbol{g}1s}$ and $\boldsymbol{E}_{\boldsymbol{g}2s}$, and the third represents the contribution of the specularly diffracted wave $\boldsymbol{E}^{(\textrm{sp})}_{\boldsymbol{g}s}$. 

For the Bragg-diffracted wave $\boldsymbol{E}_{\boldsymbol{g}\mu s}~(\mu=1,2)$ inside the crystal ($\xi_s=\varepsilon''_{\mu s}$, $z_0<0$), the contribution to the angular distribution of the photon rate is
\begin{align}
\frac{\partial^2 N_{\mu s}^{-}}{\partial \theta_x \partial \theta_y}=&N_{\textrm{e}}\tilde A_s|E_{g\mu s}|^2e^{2k_0\varepsilon''_{\mu s}a_0+(k_0\varepsilon''_{\mu s}\sigma_t)^2}\nonumber\\
&\times\bigg[1+\textrm{Erf}\bigg(-\frac{a_0}{\sigma_t}-k_0\varepsilon''_{\mu s}\sigma_t\bigg)\bigg]\Theta^{\mu s}_{\textrm{e}z},
\label{A2}
\end{align}
where
\begin{align}
\tilde A_s=\frac{e^2(\boldsymbol{e}_{\boldsymbol{g}s}\cdot\boldsymbol{e}_{\boldsymbol{v}})^2\sqrt{\pi}}{16\pi^3\hbar\epsilon_0c\,\tilde\sigma_a[1-\cos(2\theta_\textrm{B})]},
\label{A3}
\end{align}
and
\begin{align}
\Theta^{\mu s}_{\textrm{e}z}=\int_0^\infty e^{-\theta_{\textrm{e}z}^2/\tilde\sigma_a^2}\,\frac{1-e^{-2k_0L\varepsilon''_{\mu s}\theta_{\textrm{e}z}}}{\varepsilon''_{\mu s}\theta_{\textrm{e}z}}\,\textrm{d}\theta_{\textrm{e}z}.
\label{A4}
\end{align}
The Gaussian error-function factor in Eq.~(\ref{A2}) arises from integrating the beam profile $\mathcal{D}(z_0)$ over the crystal region. It vanishes when the beam lies far outside the crystal ($a_0\gg\sigma_t$), where almost no electrons traverse the crystal, and approaches $2$ when the beam lies deep inside it ($a_0\ll-\sigma_t$), in which case the contribution is instead suppressed by the exponential factor once $|a_0|$ exceeds the attenuation length $L_{\textrm{att},\mu}=(k_0\varepsilon''_{\mu s})^{-1}$. The factor $\Theta^{\mu s}_{\textrm{e}z}$ accounts for the angular spread of the electrons inside the crystal and the finite interaction length $L$. In particular, the factor $1-e^{-2k_0L\varepsilon''_{\mu s}\theta_{\textrm{e}z}}$ describes the saturation of the photon rate with increasing interaction length, since an inclined electron moves away from the surface by $\theta_{\textrm{e}z}L$ and no longer contributes once this distance exceeds $L_{\textrm{att},\mu}$.

Accounting for the interference between the two diffracted Bloch modes, the cross-term contribution to the angular distribution of the PXR photon rate is
\begin{align}
\frac{\partial^2 N_{12,s}^{-}}{\partial \theta_x \partial \theta_y}=&\,2N_{\textrm{e}}\tilde A_s\,\textrm{Re}\bigg\{E_{g1s}E^{*}_{g2s}\nonumber\\
&\times\exp\bigg[-ik_0\Delta_s a_0-\bigg(\frac{k_0\sigma_t\Delta_s}{2}\bigg)^2\bigg]\nonumber\\
&\times\bigg[1+\textrm{Erf}\bigg(-\frac{a_0}{\sigma_t}+\frac{ik_0\sigma_t\Delta_s}{2}\bigg)\bigg]\Theta_{\textrm{e}z}^{12,s}\bigg\},
\label{A5}
\end{align}
where $\Delta_s=\varepsilon_{1s}-\varepsilon^*_{2s}$ and
\begin{align}
\Theta_{\textrm{e}z}^{12,s}=\int_0^\infty e^{-\theta_{\textrm{e}z}^2/\tilde\sigma_a^2}\,\frac{1-e^{ik_0L\Delta_s\theta_{\textrm{e}z}}}{-i\Delta_s\theta_{\textrm{e}z}/2}\,\textrm{d}\theta_{\textrm{e}z}.
\label{A6}
\end{align}
For $\varepsilon_{1s}=\varepsilon_{2s}$, Eqs.~(\ref{A5}) and~(\ref{A6}) reduce to Eqs.~(\ref{A2}) and~(\ref{A4}). The imaginary part of $\Delta_s$, $\varepsilon''_{1s}+\varepsilon''_{2s}$, describes the attenuation of the cross term, and its real part, $\varepsilon'_{1s}-\varepsilon'_{2s}$, the phase difference between the two Bloch modes.

For electrons in vacuum ($z_0>0$, $\xi_s=\eta$), the specularly diffracted wave $\boldsymbol{E}^{(\textrm{sp})}_{\boldsymbol{g}s}$ contributes to the photon rate as
\begin{align}
\frac{\partial^2 N_{s}^{+}}{\partial \theta_x \partial \theta_y}=&N_{\textrm{e}}A_s\big|E_{gs}^{(\textrm{sp})}\big|^2e^{-2k_0\eta a_0+(k_0\eta\sigma_t)^2}\nonumber\\
&\times\bigg[1-\textrm{Erf}\bigg(-\frac{a_0}{\sigma_t}+k_0\eta\sigma_t\bigg)\bigg]\Theta^{\eta s}_{\textrm{e}z},
\label{A7}
\end{align}
where $A_s$ is given by Eq.~(\ref{A3}) with $\tilde\sigma_a$ replaced by $\sigma_a$, since electrons in vacuum undergo no multiple scattering,
\begin{align}
\Theta^{\eta s}_{\textrm{e}z}=\int_0^\infty e^{-\theta_{\textrm{e}z}^2/\sigma_a^2}\,\frac{1-e^{-2k_0L\eta\theta_{\textrm{e}z}}}{\eta\theta_{\textrm{e}z}}\,\textrm{d}\theta_{\textrm{e}z}.
\label{A8}
\end{align}
Here, $\eta=\sqrt{\gamma^{-2}+\theta_{gy}^2}$ depends on the emission direction. The Gaussian error-function factor in Eq.~(\ref{A7}) vanishes when the beam lies deep inside the crystal ($a_0\ll-\sigma_t$), where almost no electrons travel in vacuum, and approaches $2$ when the beam lies far outside it ($a_0\gg\sigma_t$), in which case the contribution is suppressed by the exponential factor once $a_0$ exceeds the decay length $(k_0\eta)^{-1}$.

\end{document}